\documentclass[a4paper, amsfonts, amssymb, amsmath, reprint, showkeys, nofootinbib, twoside, preprintnumbers,aps,prd]{revtex4-2}
\usepackage{xcolor}
\usepackage{graphicx}
\usepackage{dcolumn}
\usepackage{bm}
\usepackage{orcidlink}
\usepackage{hyperref}
\usepackage{enumitem}
\begin{document}
\preprint{PI/UAN-2026-742FT}
\title{\textcolor{black}{Towards the} Metric-Affine Lovelock's Gravity}
\author{Jhan N. Martínez\orcidlink{0009-0004-9969-909X}}
    \email[Correspondence email address: ]{jmartinez182@uan.edu.co}
    \affiliation{Escuela de F\'{\i}sica, Universidad Industrial de Santander,  Ciudad Universitaria, Bucaramanga 680002, Colombia\\}
    \affiliation{Departamento de F\'{\i}sica, Universidad Antonio Nari\~no, Cra 3 Este \# 47A - 15, Bogot\'a D.C. 110231, Colombia\\}
\author{Yeinzon Rodr\'iguez\orcidlink{0000-0002-9830-7128}}
    \email[Correspondence email address: ]{yeinzon@saber.uis.edu.co}
    \affiliation{Escuela de F\'{\i}sica, Universidad Industrial de Santander,  Ciudad Universitaria, Bucaramanga 680002, Colombia\\}
    \affiliation{ Centro de Investigaciones en Ciencias B\'asicas y Aplicadas, Universidad Antonio Nari\~no, Cra 3 Este \# 47A - 15, Bogot\'a D.C. 110231, Colombia\\}
\author{José F. Rodr\'iguez-Ruiz\orcidlink{0000-0003-3627-5084}}
    \email[Correspondence email address: ]{jrodriguez154@uan.edu.co}
    \affiliation{Departamento de F\'{\i}sica, Universidad Antonio Nari\~no, Cra 3 Este \# 47A - 15, Bogot\'a D.C. 110231, Colombia\\}
    \affiliation{ICRANet, Piazza della Repubblica 10, 65122, Pescara PE, Italy\\}

\begin{abstract}
Lovelock's hypotheses are a set of reasonable conditions one can impose on the gravitational action that hugely narrow the set of possible gravity theories. In four dimensions, and for a Lorentzian space-time manifold, the set of gravity theories reduces to just one:  General Relativity. This incarnation of the Ockham's razor philosophy has influenced in one way or another the research on the foundations of gravity and modified gravity theories for over fifty years. One of the hypotheses, not explicitly declared as such by Lovelock, is that the space-time manifold is Riemannian.  In this work, we have extended Lovelock's work to spacetimes that enjoy an affine structure fully independent of the metric one, i.e., to spacetimes that not only exhibit curvature but also torsion and non metricity.  \textcolor{black}{As our work relies on the Mardones and Zanelli's incomplete torsionful extension of Lovelock's work, the adjective ``incomplete'' employed here due to the fact that the latter extension does not contain the full set of gravitational actions that are both diffeomorphism invariant and free of the Ostrogradsky's instability, the former extension is incomplete too. Nevertheless, the obtained family of actions represents the first example in the literature of an extension of Lovelock's programme to fully non-Riemannian spacetimes.}
\end{abstract}
\maketitle

\section{Introduction} \label{sec1}

Once the equivalence principle led Albert Einstein to ground his gravitational theory on the framework of Riemannian geometry \cite{Einstein:1916vd}, i.e., to consider a four-dimensional manifold as the spacetime with a symmetric affine structure fully compatible with the metric one, how did he arrive to his gravitational field equations?  The path of discovery is not as linear as is presented in most textbooks and reviews but the rationale behind it, more often than never, involved the idea of linking the space-time curvature with the matter distribution.\footnote{For a very compact review about \textcolor{black}{the history of this discovery} see, e.g., Ref. \cite{thorne2000gravitation} Sec. 17.7. For a more detailed review see, e.g., Refs. \cite{10.2307/27757535, Corry:1997tz, 2009GReGr..41..661S, 2015PhT....68k..30J}.} In a formulation that contained and expanded the previous successes of Special Relativity, the relativity principle should continue playing a main role.  Thus, the distribution of matter should be described by a geometric object subjected to a local conservation law.  As a result, in this philosophy of {\it Curvature} $\Longleftrightarrow$ {\it Matter distribution}, the right hand side could not be described by anything else than the energy-momentum tensor $\mathcal{T}$.  The immediate implication of this reasoning is that the left-hand side should be given by a geometrical object $G$, later on called the Einstein tensor, that satisfied the following conditions \cite{thorne2000gravitation}:
\begin{enumerate}[label={\it E\arabic*}.]
\item it is symmetric and of type (0,2) as $\mathcal{T}$ is,
\item it is constructed from the Riemann curvature and metric tensors, and from nothing else,\footnote{The Levi-Civita volume form might as well be included in this list but nothing new would be obtained.}
\item it is divergenceless as $\mathcal{T}$ is (in coherence with the local conservation law for $\mathcal{T}$),
\item it is linear in the Riemann tensor as befits any natural measure of curvature,
\item it vanishes when spacetime is flat. \label{Ef}
\end{enumerate}

Such a geometrical object was correctly identified: $G = Ricci - \frac{1}{2} R g$, where $Ricci$ is the Ricci tensor, $R$ is the Ricci scalar, and $g$ is the metric tensor.  Thus, the gravitational field equations were finally written down as
\begin{equation}
G = \kappa \mathcal{T} \,,
\end{equation}
where $\kappa$ is a constant whose value is uncovered by going to the Newtonian limit and reproducing the universal gravitation law. The final formulation of Einstein's gravitational theory, General Relativity (GR), came just on time \cite{Einstein:1915ca,Einstein:1916vd} not to be scooped by David Hilbert's cleaver derivation employing the stationary action principle \cite{Hilbert:1915tx}.

This path of assumptions and outcomes was explicitly stated, systematically analyzed, and correctly extended to arbitrary dimensions of the space-time manifold by David Lovelock in the decade of the 1970's \cite{Lovelock:1969vyr,Lovelock:1970zsf,Lovelock:1971yv,Lovelock:1972vz}. Barring a reasonable account of details, one may say that whereas Ref. \cite{Lovelock:1969vyr} dealt with the gravitational action, the focus of Ref. \cite{Lovelock:1970zsf} moved to the gravitational field equations. In both cases, anyway, the objective was the same:  to build gravitational theories where the left member of the gravitational field equations, i.e., the part of the equations to be equated to the energy-momentum tensor $\mathcal{T}$, to be denoted by $A$, satisfies the following conditions:
\begin{enumerate}[label={\it L\arabic*}.]
\item it is symmetric and of type (0,2) as $\mathcal{T}$ is, \label{lcsymmetric}
\item it is a concomitant of $g$ and its first two derivatives, \label{lcconcomitant}
\item it is divergenceless as $\mathcal{T}$ is (in coherence with the local conservation law for $\mathcal{T}$), \label{lcdivergenceless}
\item it is linear in the second derivatives of $g$. \label{lclinear}
\end{enumerate}
After the publication of Ref. \cite{Lovelock:1969vyr}, Lovelock dived into the actual necessity of each of his conditions concluding in Refs. \cite{Lovelock:1970zsf,Lovelock:1971yv} that condition \ref{lclinear} was superfluous for a space-time dimension $D \leq 4$. Later, with the publication of Ref. \cite{Lovelock:1972vz}, he showed that condition \ref{lcsymmetric} follows from conditions \ref{lcconcomitant} and \ref{lcdivergenceless} for $D = 4$.

As stated before, and as is clear from the comparison of the Einstein conditions with the Lovelock's ones, Lovelock's procedure generalizes that followed by Einstein.
Thus, Einstein's conditions, except for \ref{Ef}, turn out to be equivalent to Lovelock's conditions for $D = 4$ (as can be checked by doing the exercises 17.1 - 17.4  proposed in Ref. \cite{thorne2000gravitation}).  Moreover, for $D \leq 4$, $A = G + \Lambda g$, where $\Lambda$ is a constant (the well known cosmological constant that spoils \ref{Ef}), turning GR and its lower-dimensional generalizations (supplemented by the cosmological constant term) into the unique gravitational theory selected by this procedure.  To be more precise, there exists another term coming from Lovelock's analysis for $D = 4$: the Gauss-Bonnet term originally introduced by Cornelius Lanczos in 1938 \cite{Lanczos:1938sf}, this being the reason why the set of theories coming from Lovelock's conditions are known as ``Lanczos-Lovelock'' theories.  In $D = 4$, this term is topological so it does not contribute to the gravitational field equations;  however, it exists and stops being topological for $D > 4$.

When $D > 4$, a multitude of other non-topological (as well as topological) terms appear in the scene making the $D \leq 4$ cases incarnations of the Ockham's razor philosophy.\footnote{{\it ``Pluralitas non est ponenda sine necessitate''}, i.e., ``Plurality must never be posited without necessity''.  The way it is invoked in this paper is a kind of ``epistemic parsimony'' according to the definitions of Ref. \cite{Tiwari:2026rbq}.}  From our point of view, this is the actual legacy of Lovelock's approach to gravity.

Lovelock's conditions are simple, clear, and predictive, but they rely on an implicit assumption:  the space-time manifold is Riemannian. This assumption comes from Einstein's way of thinking about gravity in his GR: the gravitational phenomenon is just a space-time quality, it is specifically linked to the geodesic deviation produced by the space-time curvature, the affine connection is symmetric just because it is the simplest way of implementing a locally Lorentz frame, and the affine structure must be compatible with the metric one to recover the laws of Special Relativity in the local Lorentz frame (this way implementing the equivalence principle).  There are, however, alternative procedures to implement the equivalence principle.  These alternatives keep the essence of the principle, that the gravitational phenomenon is a space-time quality, but move away from Einstein's prevalence of thinking of the curvature as the sole responsible for this phenomenon.  As discussed in several papers, including Refs. \cite{Einstein:1928:RGA,Hayashi:1979qx,Nester:1998mp,Combi:2017crv,BeltranJimenez:2019esp,Wolf:2023rad,Tiwari:2026rbq,Mulder:2026ctx}, the gravitational phenomenon can be ascribed to either a non-symmetric but still metric-compatible affine connection, what is called the teleparallel equivalent of General Relativity (TEGR) or a non-metric-compatible but still symmetric affine connection, what is called the symmetric teleparallel equivalent of General Relativity (STEGR). Although the spacetime is flat in these two cases and the geometry is non Riemannian, the resultant theories turn out to be dynamically equivalent to GR (see, e.g., Ref. \cite{Capozziello:2022zzh}).

Motivated by these facts, we have removed the non-explicitly-declared Lovelock's assumption that the space-time manifold is Riemannian.  We are not the first, however, to explore this path of reasoning. Alejandro Mardones and Jorge Zanelli in 1991 \cite{Mardones:1990qc} allowed a non-symmetric but metric-compatible affine connection in Lovelock's formulation finding, \textcolor{black}{what has been understood hitherto as, the most general family of gravitational actions} that satisfy these simple requirements:\footnote{\textcolor{black}{There is an, additional, tacit assumption: matter is minimally coupled to gravity.} \label{tacit}}
\begin{enumerate}[label={\it MZ\arabic*}.]
\item the affine connection is asymmetric but metric compatible. \label{MZ1}
\item \textcolor{black}{the gravitational action is invariant under diffeomorphisms,} \label{MZ2}
\item the corresponding Lagrangian density is constructed out of the vielbein, the spin connection one-form, 
their exterior derivatives, and products thereof, without using \textcolor{black}{the Hodge star operation}.\footnote{\textcolor{black}{This is to avoid the generation of higher-order derivatives that come from the operator ${\bm d} \star {\bm d}$ (where ${\bm d}$ is the exterior derivative and $\star$ is the Hodge star operation).}} \label{MZ3}
\end{enumerate}
It is clear that Mardones and Zanelli employ the language of differential forms which turns out to be simpler and more effective than, \textcolor{black}{but still equivalent to,} the usual tensor formulation.  Indeed, requirements \ref{MZ1}-\ref{MZ3} are equivalent to requirements \ref{lcsymmetric}-\ref{lclinear} in the Riemannian-geometry limit.
Now, regarding \ref{MZ2}, it is pertinent to make a disclaimer. Mardones and Zanelli actually state that their Lagrangian density is invariant under local Lorentz transformations \cite{Mardones:1990qc}.  In the absence of any other fundamental interaction, this might be interpreted as the law of general covariance, i.e., the statement that the Lagrangian density is built out of geometrical objects.  However, this is not enough to reduce Mardones and Zanelli's theories to the Lanczos-Lovelock's ones in the Riemannian limit.  Therefore, the correct interpretation in the light of Lovelock's construction spirit is that the action is assumed to be invariant under diffeomorphisms.  Anyway, it is worthwhile having in mind that the invariance under diffeomorphisms is not enough to guarantee the conservation of $\mathcal{T}$, either in its metric or in its canonical version, for non-Riemannian geometries (see Refs. \cite{Iosifidis:2023eom,Iosifidis:2021bad,Iosifidis:2021nra,Iosifidis:2020gth}).

\begin{figure}[h]
    \centering
    \includegraphics[width=0.5\textwidth]{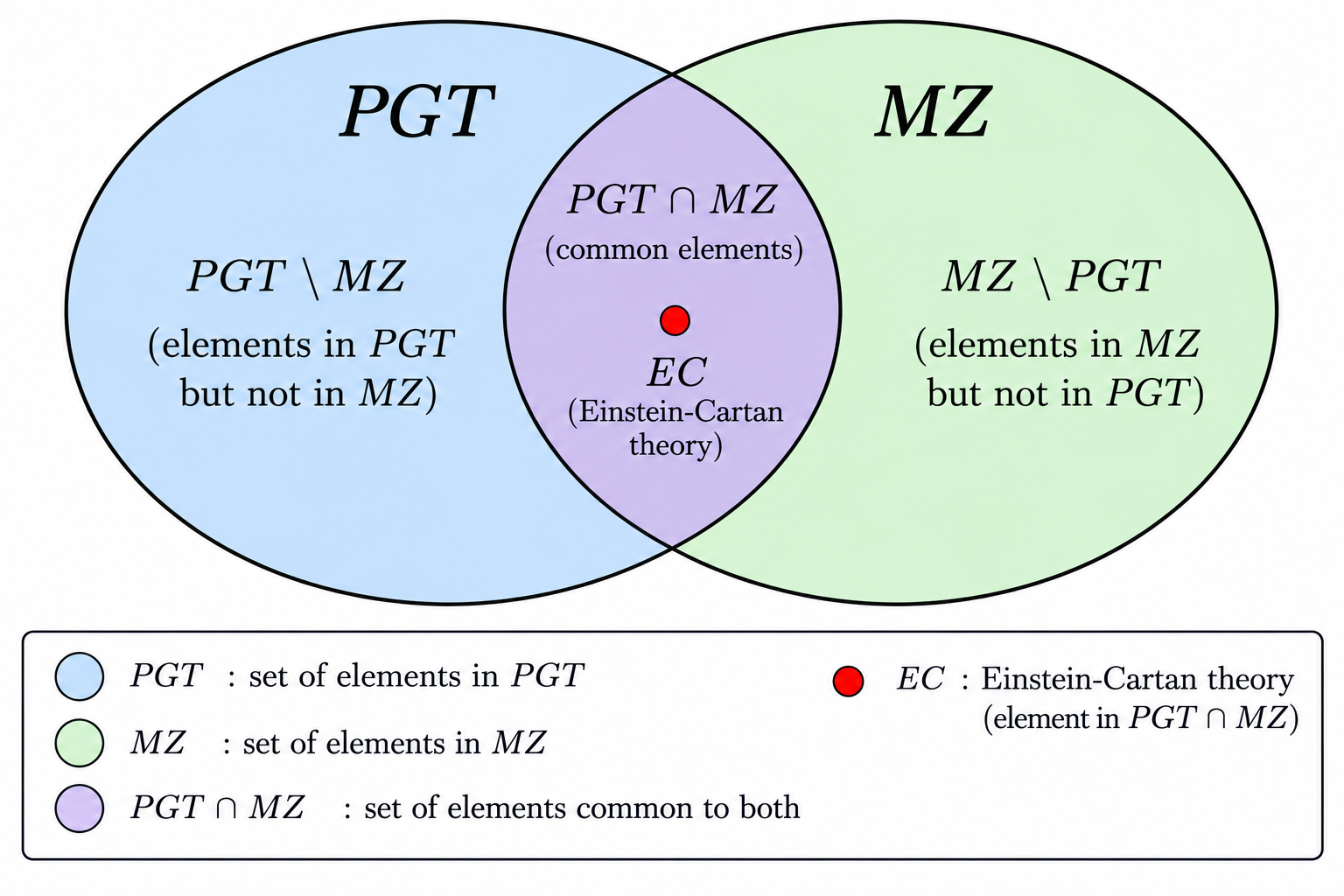}
    \caption{The PGT set of gravitational theories and the Mardones and Zanelli's set of gravitational theories do intersect but neither set is a proper set of the other one. The EC theory belongs to both sets.}
    \label{Venn}
\end{figure}

A somewhat analogous path is followed in the construction of what are called the Poincaré gauge theories of gravity (PGT) \cite{blagojevic2001gravitation,Blagojevic:2013xpa,Hehl:1976kj,Hehl1979}. In the PGT framework, the gravitational models are constructed by localizing the Poincaré group of transformations, in complete analogy with the construction of the other fundamental interactions. Nevertheless, the purpose of this construction deviates from that of Lanczos-Lovelock's theories and the Mardones and Zanelli's generalization so that \ref{MZ3} is not preserved.  Since this condition is the responsible for the avoidance of the Ostrogradsky's instability \cite{Ostrogradski,Woodard2006nt,woodard1}, PGT encompasses some pathological theories.  Thus, 
the requirements in the construction of the PGT are the following:\footnote{\textcolor{black}{See footnote \ref{tacit}.}} 
\begin{enumerate}[label={\it PGT\arabic*}.]
\item the affine connection is asymmetric but metric compatible. \label{PGT1}
\item the gravitational action is invariant under both diffeomorphisms and Poincaré gauge transformations (members of the group SO$_{\rm o}$(3,1) $\ltimes \mathbb{R}^4$). \label{PGT2}
\end{enumerate}
It is clear that \ref{PGT2} is a stronger condition than \ref{MZ2};  however, the existence of \ref{MZ3} is stronger than an inexistent {\it PGT3}.  Hence, the intersection between Mardones and Zanelli's set of theories and the PGT set is not empty but neither set is a proper set of the other one (see Fig. \ref{Venn}). 

\begin{figure}[h]
    \centering
    \includegraphics[width=0.5\textwidth]{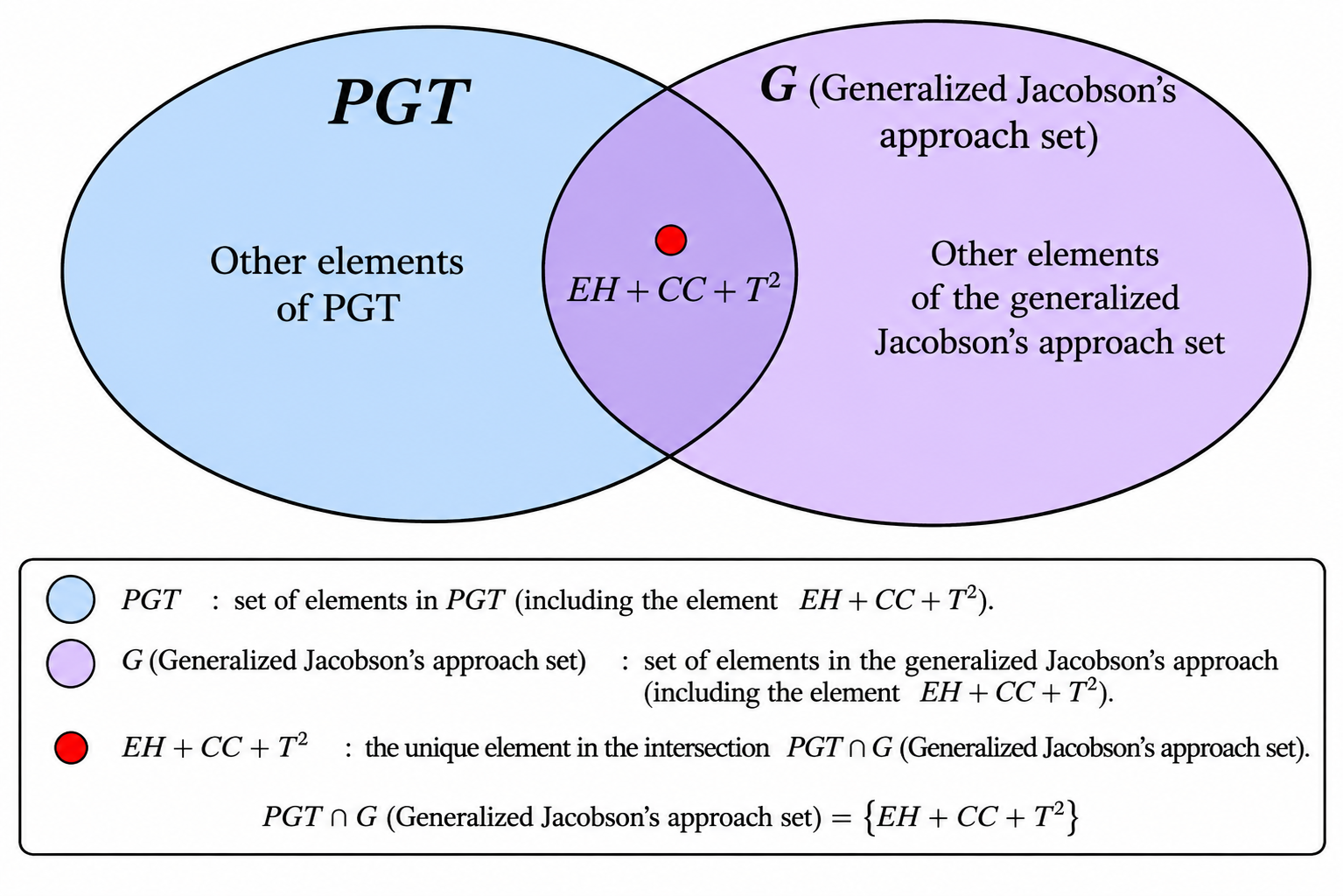}
    \caption{The intersection of the PGT set of gravitational theories and the set of theories selected by the thermodynamic Jacobson's approach, generalized for an asymmetric but metric-compatible space-time connection, reduces to just one element (see Ref. \cite{Martinez:2026lmk}).  This is the theory whose action is the Einstein-Hilbert one plus the cosmological constant term, plus a specific term quadratic in the torsion ($EH + CC + T^2$).}
    \label{Venn2}
\end{figure}

It is worthwhile mentioning that the set of theories in the Mardones and Zanelli's approach as well as in the PGT framework for $D = 4$ includes the Einstein-Cartan gravity theory (EC) \cite{Cartan:1923zea,Cartan:1924yea,cartan1925espaces,Utiyama:1956sy,Kibble:1961ba,Sciama:1964wt}. This is the archetypal example of gravity theories where the matter spin feeds the antisymmetry in the affine connection, the latter being parametrized by the torsion tensor.  EC may be qualified as the simplest gravitational theory that involves both curvature and torsion because its action is just the Einstein-Hilbert one.  
There is, however, for $D = 4$, just one theory that belongs to the intersection of the set selected by the PGT approach and considerations about the link between gravity, quantum theory, and thermodynamics \cite{Jacobson:1995ab}:  this is the theory whose action is the Einstein-Hilbert one supplemented by the cosmological constant term and a specific quadratic term in the torsion \cite{Martinez:2026lmk} (see Fig. \ref{Venn2}).\footnote{This result is just valid when $\mathcal{T}$ is identified as its metric version.} As these considerations lead us to conclude that the gravitational phenomenon is the dynamical response of spacetime to the first law of thermodynamics, it is reasonable and provocative to state that the latest mentioned theory is the classical theory selected by Nature. \textcolor{black}{As described in Ref. \cite{Martinez:2026lmk}, this theory is both diffeomorphism invariant and free of the Ostrogradsky's instability \cite{Ostrogradski,Woodard2006nt,woodard1}.}

The PGT framework has been extended to the general case where the affine structure of the space-time manifold has nothing to do with the respective metric structure.  A new degree of freedom that characterizes the departure of the affine connection from the metric compatibility appears in the scene; this is the non metricity tensor.  The general framework that encompasses the resultant gravitational theories is called the metric-affine gravity (MAG) framework \cite{Blagojevic:2013xpa,Hehl:1994ue,JimenezCano:2021rlu}.  It is based on the following requirements:\footnote{\textcolor{black}{See footnote \ref{tacit}.}}
\begin{enumerate}[label={\it MAG\arabic*}.]
\item the affine connection is asymmetric and metric incompatible. \label{MAG1}
\item the gravitational action is invariant under both diffeomorphisms and general affine group gauge transformations (members of GL($\mathbb{R}^4$) $\ltimes \mathbb{R}^4$). \label{MAG2}
\end{enumerate}
Of course, \ref{MAG2} contains \ref{PGT2}. Our purpose in this paper is to generalize Mardones and Zanelli's approach to fully non-Riemannian spacetimes, i.e., those with both torsion and non metricity.  We will concentrate on the parity-even terms. Our starting requirements will be \ref{MZ1} to \ref{MZ3}.

\section{Non-Riemannian geometry} \label{sec3}
In the following, Greek indices will make reference to a coordinate basis, while Latin indices will make reference to a general basis; in both cases, they run from 0 to $D$.  The material presented in this section is standard and is discussed in several documents, e.g., Refs.  \cite{thorne2000gravitation,JimenezCano:2021rlu,PercacciBook}.

\subsection{A very short tour around non-Riemannian geometry in the tensor formulation}
A general affine connection on the base space-time manifold can be described by its coefficients $\Gamma^{\nu}{}_{\alpha \mu}$ whereas a general metric tensor on the same manifold can be described by its coefficients $g_{\mu \nu}$. 
The former can be expressed as \cite{schouten2013ricci}
\begin{equation}
\Gamma^{\nu}{}_{\alpha \mu}=\mathring{\Gamma}^{\nu}{}_{\alpha \mu}+\tilde{\Gamma}^{\nu}{}_{\alpha \mu} \,,
\label{MAG01}
\end{equation}
where 
\begin{equation}
\mathring{\Gamma}^{\nu}_{\hspace{2mm}\alpha \mu}=\frac{1}{2}g^{\nu \beta}(\partial_{\alpha}g_{\beta \mu}+\partial_{\mu}g_{\alpha \beta}-\partial_{\beta}g_{\mu \alpha}) \,,
\label{MAG02}
\end{equation}
are the connection coefficients induced by the metric, i.e., the components of the Levi-Civita connection \cite{lee2018introduction},\footnote{Throughout this manuscript, quantities with an over-circle, e.g. $\mathring{\Gamma}$, will denote objects defined with respect to the Levi-Civita connection.} and
\begin{align}
\begin{aligned}
\tilde{\Gamma}^{\nu}_{\hspace{2mm}\alpha \mu}=& \frac{1}{2}(T^{\nu}{}_{\alpha \mu}-T_{\alpha \mu}{}{}^{\nu}-T_{\mu \alpha}{}{}^{\nu}) \\
& +\frac{1}{2}(-Q^{\nu}{}_{\alpha \mu}+Q_{\mu \alpha}{}{}^{\nu}+Q_{\alpha \mu}{}{}^{\nu}) \,,
\label{MAG03}
\end{aligned}
\end{align}
are the components of the distortion tensor.  These, in turn, are given in terms of the components of the torsion tensor
\begin{equation}
T^{\nu}{}_{\alpha \mu}\equiv{\Gamma}^{\nu}_{\hspace{2mm}\alpha \mu}-{\Gamma}^{\nu}{}_{\mu \alpha}=\tilde{\Gamma}^{\nu}{}_{\alpha \mu}-\tilde{\Gamma}^{\nu}{}_{\mu \alpha} \,,
\label{MAG04}
\end{equation}
and the components of the non-metricity tensor
\begin{equation}
Q_{\mu \alpha \beta}\equiv -\nabla_{\mu}g_{\alpha \beta} \,,
\end{equation}
where, in the previous expression, $\nabla_\mu$ represents the components of the covariant derivative associated with the general affine connection. On the other hand, as is well known \cite{lee2018introduction}, the curvature Riemann tensor is given by
\begin{equation}
R^{\rho}_{\hspace{2mm}\sigma \mu \nu}\equiv\partial_{\mu}\Gamma^{\rho}_{\hspace{2mm}\nu \sigma}-\partial_{\nu}\Gamma^{\rho}_{\hspace{2mm}\mu \sigma}+\Gamma^{\rho}_{\hspace{2mm}\mu \lambda}\Gamma^{\lambda}_{\hspace{2mm}\nu \sigma}-\Gamma^{\rho}_{\hspace{2mm}\nu \lambda}\Gamma^{\lambda}_{\hspace{2mm}\mu \sigma} \,.
\label{eqA02}
\end{equation}

\subsection{Frame and coframe fields on a manifold} 
Now, we will quickly introduce the Vielbein formalism in the language of
differential forms. We start by considering an arbitrary smooth 
section $\textbf{e}_{b}$ of the tangent bundle, which we will call a member of the frame field, and the 
corresponding dual section ${\bm \vartheta}^a$ in the cotangent bundle,
 which we will call a member of the coframe field.
The coframe field $\{{\bm \vartheta}^a\}$ is dual to the frame field $\{\textbf{e}_{a}\}$, the latter called Vielbein, if
\begin{equation}
{\bm \vartheta}^a(\textbf{e}_{b})=\delta^{a}_{b} \,.
\end{equation}
The members of $\{\textbf{e}_{a}\}$ and $\{{\bm \vartheta}^a\}$ can be expressed in terms of some reference coordinate basis:
\begin{equation}
\textbf{e}_{a}=e^{\mu}_{\hspace{2mm}a} {\bm \partial}_{\mu} \,,\hspace{5mm} {\bm \vartheta}^a=e_{\mu}^{\hspace{2mm}a} {\bm d x^\mu} \,.
\end{equation}
%
Having a frame field $\{\textbf{e}_{a}\}$ over a manifold, we can compute the Lie bracket of its members:
\begin{equation}
[\textbf{e}_{a},\textbf{e}_{b}]=-\Omega_{ab}^{\hspace{3mm}c}\textbf{e}_{c} \,,
\end{equation}
where we have introduced the anholonomy coefficients
\begin{equation}
\Omega_{ab}^{\hspace{3mm}c}\equiv e^{\mu}_{\hspace{2mm}a} e^{\nu}_{\hspace{2mm}b}\Omega_{\mu \nu}^{\hspace{3mm}c} \,, \hspace{5mm} \Omega_{\mu \nu}^{\hspace{3mm}c} \equiv 2 \partial_{[\mu}e_{\nu]}^{\hspace{2mm}c} \,,
\end{equation}
the brackets meaning normalized antisymmetrization.
A useful shorthand notation will be
\begin{equation}
{\bm \vartheta}^{a_1...a_k}\equiv {\bm \vartheta}^{a_1}\wedge...\wedge {\bm \vartheta}^{a_k} \,,
\end{equation}
for the wedge product of members of the coframe field, and
\begin{equation}
{\bm d x^{\mu_1...\mu_k}}\equiv{ \bm d x^{\mu_1}}\wedge...\wedge {\bm d x^{\mu_k}} \,,
\end{equation}
for the wedge product of members of the reference coordinate coframe.

\subsection{The metric and the metric-induced volume form} 
The metric determines a natural isomorphism (the musical isomorphism) between the tangent space and the cotangent space at each point of the base space-time manifold. Going from the reference coordinate basis to the coframe one, the components of the space-time metric can be written as
\begin{equation}
\gamma_{a b}\equiv e^{\mu}{}_{a} e^{\nu}{}_{b} g_{\mu \nu} \,.
\end{equation}
The metric also induces a canonical volume $D$-form given by
\begin{equation}
\textbf{vol}_{g} \equiv \frac{1}{D!} \mathcal{E}_{a_1 ...a_D} {\bm \vartheta}^{a_1...a_D} \,,
\end{equation}
where $\mathcal{E}_{a_1 ...a_D}$ are the components of the Levi-Civita tensor in $D$ dimensions which, in turn, are given in terms of the Levi-Civita symbol $\epsilon_{a_1 ... a_D}$ as
\begin{equation}
\mathcal{E}_{a_1 ...a_D}\equiv \sqrt{-\gamma} \hspace{1mm} \epsilon_{a_1 ... a_D} \,,
\end{equation}
$\gamma$ being the determinant of the matrix whose components are $\gamma_{ab}$. Thus, in a coordinate arbitrary frame, we find
\begin{equation}
\textbf{vol}_g\equiv \frac{1}{D!}\sqrt{-g} \hspace{1mm}\epsilon_{\mu_1 ... \mu_D} {\bm d x^{\mu_1...\mu_D}} 
\,, \label{volume}
\end{equation}
where 
\begin{equation}
\sqrt{-g} \ \epsilon_{\mu_1 ... \mu_D} \equiv \sqrt{-\gamma} \ \epsilon_{a_1 ... a_D} e_{\mu_1}^{\hspace{3mm}a_1}...e_{\mu_D}^{\hspace{3mm}a_D} \,.
\end{equation}

\subsection{The affine and spin connections}
The coefficients of the affine connection in the base space-time manifold, $\Gamma_{\mu \nu}^{\hspace{3mm} \lambda}$, are related to the coefficients of the spin connection in the frame bundle, $\omega_{\mu a}^{\hspace{3mm}b}$, by
\begin{equation}
\Gamma_{\mu \nu}^{\hspace{3mm} \lambda} = e_{\nu}^{\hspace{2mm}a}e^{\lambda}_{\hspace{2mm}b}\omega_{\mu a}^{\hspace{3mm}b}+e^{\lambda}_{\hspace{2mm}a}\partial_{\mu}e_{\nu}^{\hspace{2mm}a} \,.
\end{equation}
The spin connection is the 1-form defined by
\begin{equation}
\textbf{$\omega$}_{a}^{\hspace{2mm}b}\equiv \omega_{\mu a}^{\hspace{3mm}b}{\bm d x^{\mu}} \,.
\end{equation}
Thus, $\omega_{\mu a}^{\hspace{3mm}b}$ can be related to $\omega_{abc}$ by means of the expression
\begin{equation}
\omega_{a b c}\equiv \gamma_{d c}e^{\mu}{}_{a}\omega_{\mu b}{}^{d} \,,
\end{equation}
where
\begin{align}
\begin{aligned}
\omega_{cab} = &\frac{1}{2}(\partial_{c}\gamma_{ba}+\partial_{a}\gamma_{cb}-\partial_{b}\gamma_{ca})-\frac{1}{2}(\Omega_{cab}+\Omega_{bca}-\Omega_{abc})\\
&+\frac{1}{2}(T_{cab}+T_{bca}-T_{abc})+\frac{1}{2}(Q_{cab}+Q_{abc}-Q_{bca}) \,.
\end{aligned}
\end{align}
In the previous expression, $T_{abc}$ and $Q_{abc}$ are given by
\begin{equation}
T_{abc} \equiv \gamma_{ad} e_\nu^{\;\;d} e^\alpha_{\;\;b} e^\mu_{\;\;c} T^\nu_{\;\;\alpha \mu} \,, \quad Q_{abc} \equiv \gamma_{ad} e_\nu^{\;\;d} e^\alpha_{\;\;b} e^\mu_{\;\;c} Q^\nu_{\;\;\alpha \mu} \,.
\end{equation}

\subsection{Curvature, torsion, and non-metricity forms}
We define the curvature 2-form, the torsion 2-form, and the non metricity 1-form, respectively, as
\begin{align}
\textbf{R}_{a}^{\hspace{2mm}b} & \equiv {\bm d}\omega_a^{\hspace{2mm}b}+\textbf{$\omega$}_{c}^{\hspace{2mm}b} \wedge \textbf{$\omega$}_{a}^{\hspace{2mm}c} \,, \\
\textbf{T}^{a}&\equiv \textbf{D}{\bm \vartheta}^{a} \,,\\
\textbf{Q}_{ab} &\equiv - \textbf{D}\gamma_{ab} \,,
\end{align}
where $\textbf{D}$ is the covariant exterior derivative constructed with the spin connection:
\begin{align}
\begin{aligned}
\textbf{D} \textbf{$\alpha$}_{a...}^{\hspace{5mm}b...}\equiv {\bm d}\alpha_{a...}^{\hspace{5mm}b...}&+\omega_c^{\hspace{2mm}b}\wedge \textbf{$\alpha$}_{a...}^{\hspace{5mm}c...}+... \\
&-\omega_a^{\hspace{2mm}c}\wedge \textbf{$\alpha$}_{c...}^{\hspace{5mm}b...}-... \,.
\end{aligned}
\end{align}
In terms of their components in the reference coordinate basis, these differential-form fields are given by
\begin{align}
\textbf{R}_{a}^{\hspace{2mm}b} &=\frac{1}{2}R_{\mu \nu a}^{\hspace{5mm}b} {\bm d}x^{\mu \nu} \,, \\
\textbf{T}^{a} &=\frac{1}{2}T_{\mu \nu}^{\hspace{3mm}a} {\bm d}x^{\mu \nu} \,, \\
\textbf{Q}_{ab} &=Q_{\mu ab} {\bm d}x^{\mu} \,,
\end{align}
where
\begin{align}
R_{\mu \nu a}{}^{b}\equiv&R_{\mu \nu \alpha}{}^{\beta} e^{\alpha}{}_{a} e_{\beta}{}^{b}  \,, \\
T_{\mu \nu}{}^{a}\equiv&e_{\alpha}{}^{a} T_{\mu \nu}{}^{\alpha} \,, \\
Q_{\mu ab}\equiv&e^{\alpha}{}_{a} e^{\beta}{}_{b} Q_{\mu  \alpha \beta} \,.
\end{align}
It is worthwhile noticing that the curvature 2-form, the torsion 2-form, and the non metricity 1-form satisfy the following associated Bianchi identities: 
\begin{align}
\begin{aligned}
\textbf{D}\textbf{R}_{a}^{\hspace{2mm}b} &=0 \,, \\
\textbf{D}\textbf{T}^{a} &=\textbf{R}_{b}^{\hspace{2mm}a}\wedge {\bm \vartheta}^{b} \,, \\
\textbf{D}\textbf{Q}_{ab} &=\textbf{R}_{(ab)} \,,
\end{aligned} \label{bi}
\end{align}
where the brackets mean normalized symmetrization.

\section{On previous works} \label{sec2}
We will now briefly review Lovelock's approach applied to a Riemannian spacetime as well as to a non-Riemannian spacetime whose connection is asymmetric but compatible with the metric structure.  As a result, we will obtain a selected family of gravity theories in each case.  For a four-dimensional spacetime, this family \textcolor{black}{reduces to} GR in the first case \cite{Lovelock:1969vyr,Lovelock:1970zsf,Lovelock:1971yv,Lovelock:1972vz,Lanczos:1938sf} and \textcolor{black}{includes} EC in the second case \cite{Mardones:1990qc}.

\subsection{Lovelock's theorem}
Given an arbitrary volume form $\star f$, where $f$ is a scalar field, its integral is a scalar.  Therefore, the gravitational action in $D$ dimensions must be built as $\int \star f$ with $f$ suitably chosen and being a scalar function.  In the following, the possible volume $D$-forms $\star f$ constructed with the Levi-Civita volume $D$-form, $\textbf{vol}_{g}$, \textcolor{black}{and that satisfy Lovelock's requirements,} will be called Lovelock's invariants.  

Starting from \ref{lcsymmetric}-\ref{lclinear}, the $k$-th order Lovelock invariant is the $D$-form given by
\begin{equation}
\mathring{\textbf{L}}_{k}^{(D)} \equiv \mathring{\textbf{R}}^{a_1 a_2}\wedge ... \wedge \mathring{\textbf{R}}^{a_{2k-1}a_{2k}}\wedge \star {\bm \vartheta}_{a_1 ... a_{2k}} \,.
\label{lov01}
\end{equation}
When $D<2k$, this expression implies that $\mathring{\textbf{L}}_{k}^{(D)}=0$ and, moreover, if $D$ is even, the term $\mathring{\textbf{L}}_{k}^{(2k)}$ is a boundary term \cite{Mardones:1990qc,JANSSEN2019134996,Yale:2011usf}.
For example, for $D=2$, the unique non-trivial invariant is known as the Einstein-Palatini invariant and is given by
\begin{equation}
\mathring{\textbf{L}}_1^{(2)}\equiv\mathcal{E}^{a}_{\hspace{2mm}b}\mathring{\textbf{R}}_{a}^{\hspace{2mm}b} \,,
\label{lov02}
\end{equation}
which turns out to be a boundary term.
The next non-vanishing term appears for $D=4$ and is given by
\begin{equation}
\mathring{\textbf{L}}_{2}^{(4)}\equiv\mathcal{E}_{abcd}\mathring{\textbf{R}}^{ab}\wedge\mathring{\textbf{R}}^{cd} \,,
\label{lov03}
\end{equation}
this being the Gauss-Bonnet term already discussed in the introduction (see Ref. \cite{Lanczos:1938sf}). Therefore, for $D=4$, the only non-trivial and non-topological invariant is
\begin{equation}
\mathring{\textbf{L}}_1^{(4)}\equiv\mathring{\textbf{R}}^{ab}\wedge\star {\bm \vartheta}_{ab} \,,
\label{lov04}
\end{equation}
which corresponds to the Einstein-Hilbert action.

In general, the Lagrangian in $D$ dimensions, built from the Lovelock's invariants, is given by
\begin{equation}
\mathring{\textbf{L}}_{\text{Lov}}^{(D)}\equiv \sum_{i=0}^{[D/2]} \alpha_{i} \mathring{\textbf{L}}_{i}^{(D)},
\label{lov05}
\end{equation}
where $[D/2]$ denotes the integer part of the fraction, $\alpha_{i}$ are arbitrary constants, and the term $\mathring{\textbf{L}}^{(D)}_{[D/2]}$ is a boundary term as long as $D$ is even.

The Lovelock's invariants are very important because they lead to gravitational theories where only two degrees of freedom propagate, the graviton is massless, and the gravitational field equations are second order (avoiding, this way, the Ostrogradsky's instability \cite{Ostrogradski,Woodard2006nt,woodard1}). 

\subsection{Lovelock-Cartan's (Mardones-Zanelli's) theory of gravity}
Starting from \ref{MZ1}-\ref{MZ3}, a $k$-th order invariant is the $D$-form given by
\begin{equation}
\textbf{L}_{k}^{(D)} \equiv \textbf{R}^{a_1 a_2}\wedge ... \wedge \textbf{R}^{a_{2k-1}a_{2k}}\wedge \star {\bm \vartheta}_{a_1 ... a_{2k}},
\label{lovc01}
\end{equation}
which is the same invariant as in Eq. (\ref{lov01}) except for the fact that the curvature 2-form is defined with respect to a general asymmetric but metric-compatible connection. \textcolor{black}{Notice that, although the use of the Hodge star operation is clearly banned in \ref{MZ3}, the invariant in Eq. (\ref{lovc01}) does involve such an operation. On the other hand,} when $D<2k$, Eq. (\ref{lovc01}) implies that $\textbf{L}_{k}^{(D)}=0$ and, moreover, if $D$ is even, the term $\textbf{L}_{k}^{(2k)}$ is a boundary term \cite{Mardones:1990qc}. 

Now, let us define the following terms:
\begin{align}
\textbf{R}_{A}&\equiv\textbf{R}_{a_1}^{\hspace{2mm}a_2}\wedge...\wedge\textbf{R}_{a_{A}}^{\hspace{3mm} a_1} \,, 
\label{lovc02} \\
\textbf{t}_{A}&\equiv \textbf{T}^{a_1}\wedge\textbf{R}_{a_1}^{\hspace{2mm}a_2}\wedge...\wedge\textbf{R}_{a_{A}}^{\hspace{3mm}b}\wedge \textbf{T}_{b} \,,
\label{lovc03} \\
\textbf{V}_{A}&\equiv {\bm \vartheta}^{a_1}\wedge\textbf{R}_{a_1}^{\hspace{2mm}a_2}\wedge...\wedge\textbf{R}_{a_{A}}^{\hspace{3mm}b}\wedge {\bm \vartheta}_{b} \,,
\label{lovc04} \\
\textbf{K}_{A}&\equiv \textbf{T}^{a_1}\wedge\textbf{R}_{a_1}^{\hspace{2mm}a_2}\wedge...\wedge\textbf{R}_{a_{A}}^{\hspace{3mm}b}\wedge {\bm \vartheta}_{b} \,.
\label{lovc05}
\end{align}
We can easily check that, since the spin connection is antisymmetric, the $\textbf{R}_A$ and $\textbf{t}_A$ with odd $A$ and the $\textbf{V}_A$ with even $A$ vanish. Another invariant is then given by
\begin{align}
\tilde{\textbf{L}}_{\textbf{A}}^{(D)}\equiv &\textbf{R}_{A_1}\wedge...\wedge\textbf{R}_{A_r}\wedge\textbf{t}_{B_1}\wedge...\wedge\textbf{t}_{B_s}\wedge\textbf{V}_{C_1}\wedge... \nonumber \\
&\wedge\textbf{V}_{C_u}\wedge\textbf{K}_{D_1}\wedge...\wedge\textbf{K}_{D_v} \,,
\label{lovc06}
\end{align}
so that \textcolor{black}{a} general Lagrangian, in $D$ dimensions, 
built from the invariants in Eqs. (\ref{lovc01}) and (\ref{lovc06}), is given by
\begin{equation}
\textbf{L}_{MZ}^{(D)}\equiv\sum_{i=0}^{[D/2]} \alpha_{i}\textbf{L}_{i}^{(D)}+\sum \tilde{\alpha}_{\textbf{A}}\tilde{\textbf{L}}_{\textbf{A}}^{(D)} \,,
\label{lovc07}
\end{equation}
$\alpha_{i}$ and $\tilde{\alpha}_{\textbf{A}}$ being arbitrary constants. The total amount of indices in $\textbf{A}=(A_1,...,A_r,B_1,...,B_s,C_1,...,C_u,D_1,...,D_v)$ must be such that $\tilde{\textbf{L}}_{\textbf{A}}^{(D)}$ is a $D$-form; moreover, no pair of $D_i$ indices can be equal since, by construction, terms of the form $\textbf{K}_{A}\wedge \textbf{K}_{A}$ vanish. At least for parity-even terms, \textcolor{black}{Mardones and Zanelli state in their paper \cite{Mardones:1990qc} that the Lagrangian in Eq. (\ref{lovc07}) exhausts all the possibilities in agreement with conditions \ref{MZ1} to \ref{MZ3}.}

In this context, the Bianchi identities in Eq. (\ref{bi}) become
\begin{align}
{\bm d}\Big(\textbf{R}_{A} \Big) &=0 \,,
\label{lovc08} \\
{\bm d}\Big(\textbf{t}_{A} \Big)& =
\begin{cases}
-2\textbf{K}_{A+1} & \text{if $A$ is even} \,, \\
0 & \text{if $A$ is odd} \,,
\end{cases}
\label{lovc10} \\
{\bm d}\Big( \textbf{V}_{A} \Big) &=
\begin{cases}
-2\textbf{K}_{A} & \text{if $A$ is odd} \,, \\
0 & \text{if $A$ is even} \,,
\end{cases}
\label{lovc11} \\
{\bm d}\Big(\textbf{K}_{A} \Big) &=\textbf{V}_{A+1}+\textbf{t}_{A} \,. \label{lovc09}
\end{align}

\begin{figure}[h]
    \centering
    \includegraphics[width=0.5\textwidth]{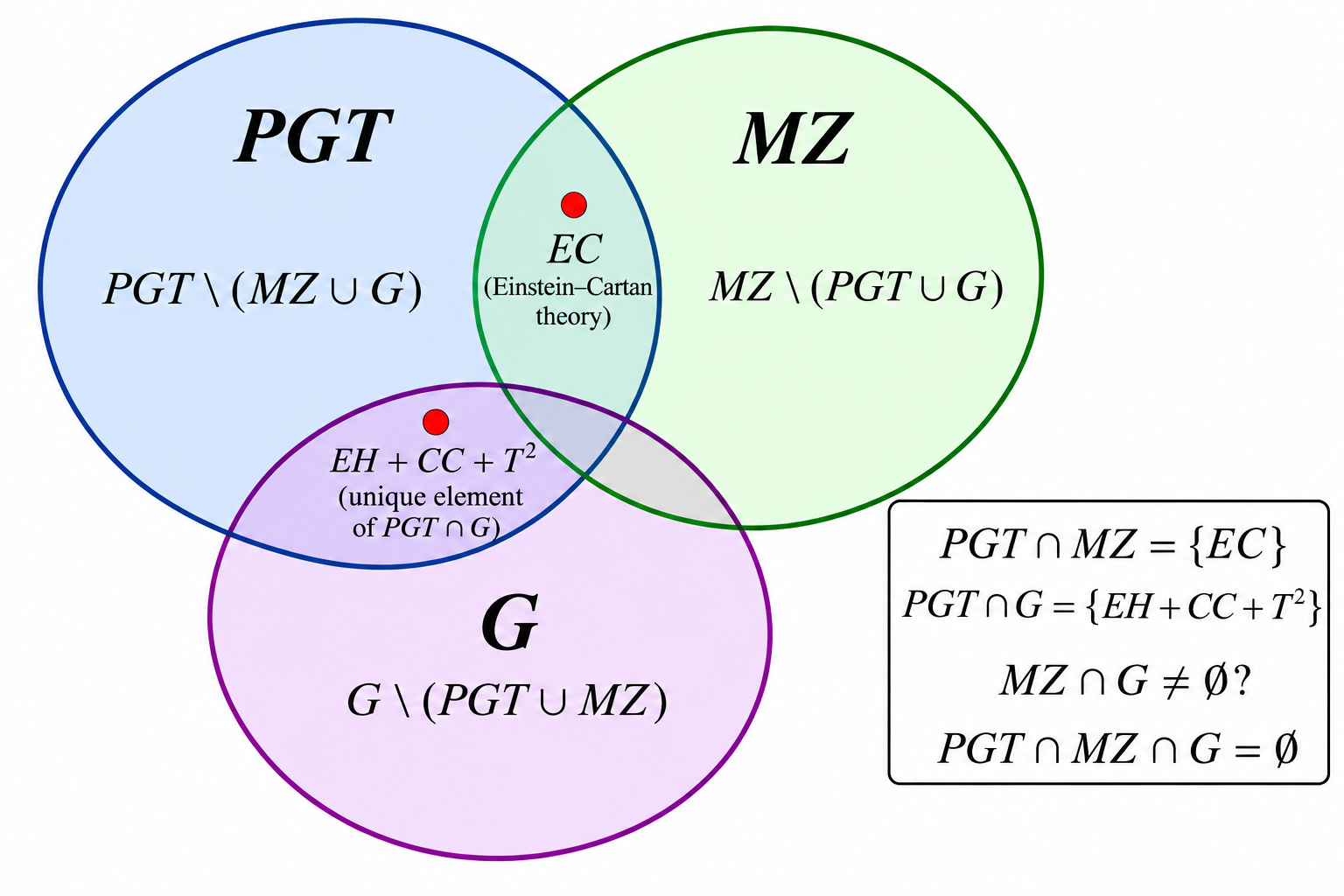}
    \caption{The intersection of the PGT set, the Mardones and Zanelli's set \textcolor{black}{of Ref. \cite{Mardones:1990qc}}, and the thermodynamic Jacobson's approach set, the latter being generalized for an asymmetric but metric-compatible space-time connection, \textcolor{black}{is the empty set.}}
    \label{Venn3}
\end{figure}

\begin{figure}[h]
    \centering
    \includegraphics[width=0.5\textwidth]{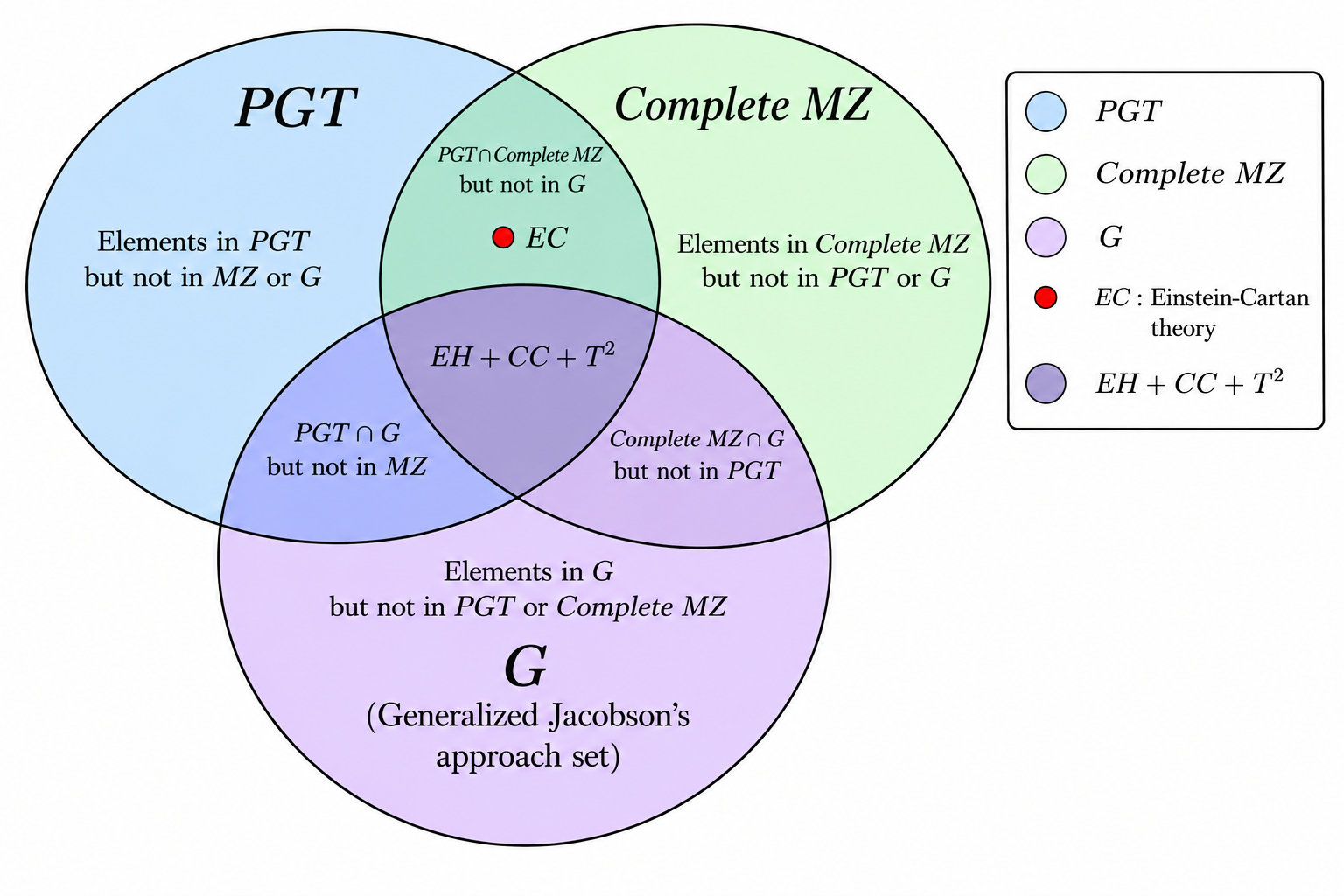}
    \caption{\textcolor{black}{The intersection of the PGT set, the Mardones and Zanelli's set once its construction has been completed according to the original Lovelock's spirit, and the thermodynamic Jacobson's approach set, the latter being generalized for an asymmetric but metric-compatible space-time connection, should not be the empty set. Instead, it should reduce to the theory given by the Einstein-Hilbert action plus cosmological constant plus quadratic torsion term obtained in Ref. \cite{Martinez:2026lmk}.  The EC theory could not belong to this triple intersection.}}
    \label{Venn4}
\end{figure}

For example, for $D=2$, the unique non-trivial invariant is given by
\begin{equation}
\textbf{L}_1^{(2)}\equiv\mathcal{E}^{a}_{\hspace{2mm}b}\textbf{R}_{a}^{\hspace{2mm}b},
\label{lovc12}
\end{equation}
which is the Einstein-Palatini term, it again being a boundary term.
In the special case of $D=4$, we have
\begin{align}
\begin{aligned}
\textbf{L}_{MZ}^{(4)}\equiv&\star \alpha_0 + \alpha_{1}\textbf{R}^{ab}\wedge\star \textbf{$\vartheta$}_{ab}+\alpha_{2}\mathcal{E}_{abcd}\textbf{R}^{ab}\wedge\textbf{R}^{cd}\\
&+\tilde{\alpha}_1 \textbf{R}_{2}+\tilde{\alpha}_2 \textbf{t}_{0} +\tilde{\alpha}_3\textbf{V}_{1} \,,
\label{lovc13}
\end{aligned}
\end{align}
where the Gauss-Bonnet term 
\begin{equation}
\textbf{L}_{2}^{(4)} \equiv \mathcal{E}_{abcd}\textbf{R}^{ab}\wedge\textbf{R}^{cd} \,, \label{gb4}
\end{equation}
is, again, a boundary term as well as $\textbf{R}_{2}$ is; hence, because of the generalized Bianchi identity in Eq. (\ref{lovc09}) for $A = 0$, whose right member is the Nieh-Yan invariant \cite{10.1063/1.525379}, \textcolor{black}{and leaving aside the topological terms,} we can reduce Eq. (\ref{lovc13}) to 
\begin{equation}
\textbf{L}_{MZ}^{(4)}=\star \alpha_0 +\alpha_{1}\textbf{R}^{ab}\wedge\star \textbf{$\vartheta$}_{ab}+(\tilde{\alpha}_2-\tilde{\alpha}_3) \textbf{t}_{0} \,,
\label{lovc14}
\end{equation}
which corresponds to the cosmological constant term plus the Einstein-Hilbert action plus a torsion squared term; moreover, if we chose $\tilde{\alpha}_2=\tilde{\alpha}_3$,
only the terms $\textbf{L}_{0}^{(4)}$ and $\textbf{L}_{1}^{(4)}$ would remain; these quantities correspond to the cosmological constant and the Einstein-Hilbert terms \textcolor{black}{reproducing, this way, EC \cite{Cartan:1923zea,Cartan:1924yea,cartan1925espaces,Utiyama:1956sy,Kibble:1961ba,Sciama:1964wt} plus a cosmological constant. What is even more interesting, however, is that there does not exist any combination of the parameters $\alpha_0, \alpha_1, \tilde{\alpha}_2$ and $\tilde{\alpha}_3$ that reproduces the intersection between the PGT set of gravitational theories and the set obtained by means of the generalization of the thermodynamic Jacobson's approach to asymmetric but metric-compatible space-time connections \cite{Martinez:2026lmk} (see Fig. \ref{Venn3}). This is easy to understand on the basis that \ref{MZ3} prohibits the use of the Hodge star operation (although the latter is employed in Eq. (\ref{lovc01})) but is impossible to reconcile with the fact that the purpose of generalizing Lanczos-Lovelock's gravity theories by the introduction of torsion is to end up with gravitational actions that are both invariant under diffeomorphisms and free of the Ostrogradsky's instability.  Then, it is clear that although the construction of Mardones and Zanelli's may be complete according to \ref{MZ1} to \ref{MZ3}, despite the ambiguous introduction of the Hodge star operation in Eq. (\ref{lovc01}), it is incomplete in the sense that does not include invariants in the spirit of Lovelock's construction:  those that are invariant under diffeomorphisms and that lead to field equations not higher than second order.  The completion of the Mardones and Zanelli's construction, in the lines just described (i.e., by suitably modifying \ref{MZ3}), will be part of  forthcoming research and should lead to the diagram in Fig. \ref{Venn4}.}

\textcolor{black}{For the record, Table \ref{addTterms} lists the number of independent parity-even terms, involving the torsion 2-form, to be added to the (modified) Lovelock's Lagrangian according to Mardones and Zanelli's construction.} Table \ref{expTterms} explicitly shows these terms; those marked with (*) are contributions to the Lagrangian that are locally exact \cite{Mardones:1990qc}.

\begin{table}[h!]
\begin{tabular}{c|c}
$D$ & $T(D)$ \\ \hline
1 & 0    \\ \hline
2 & 0    \\ \hline
3 & 1    \\ \hline
4 & 3    \\ \hline
5 & 1    \\ \hline
6 & 0    \\ \hline
7 & 4    \\ \hline
8 & 10    \\ \hline \hline
\end{tabular}
\caption{This table shows the number of additional independent parity-even terms in the Lagrangian involving the torsion 2-form, $T(D)$, for each dimension from $D = 1$ to $D = 8$, in the absence of non metricity \cite{Mardones:1990qc}.} \label{addTterms}
\end{table}

\begin{table}[h!]
\begin{tabular}{c|c}
$D$ & $\tilde{\textbf{L}}_{\textbf{A}}^{(D)}$ \\ \hline
1 & - \\ \hline
2 & - \\ \hline
3 & $\textbf{K}_{0}^{*}$    \\ \hline
4 & $\textbf{R}_{2}^{*}$, $\textbf{V}_{1}$, $\textbf{t}_{0}$    \\ \hline
5 &   $\textbf{K}_{1}^{*}$  \\ \hline
6 &  -   \\ \hline
7 &  $\textbf{R}_{2}\wedge \textbf{K}_{0}^{*}$, $\textbf{V}_{1}\wedge\textbf{K}_{0}$, $\textbf{t}_{0}\wedge \textbf{K}_{0}$, $\textbf{K}_{2}^{*}$   \\ \hline
8 & $\textbf{R}_{4}^{*}$, $\textbf{R}_{2} \wedge \textbf{R}_{2}^{*}$, $\textbf{R}_{2} \wedge \textbf{V}_{1}$, $\textbf{V}_{3}$, $\textbf{V}_{1} \wedge \textbf{V}_{1}$,  \\ 
 & $\textbf{t}_{0} \wedge \textbf{t}_{0}$, $\textbf{R}_{2} \wedge \textbf{t}_{0}$, $\textbf{t}_{2}$,  $\textbf{V}_{1} \wedge \textbf{t}_{0}$, $\textbf{K}_{1}\wedge \textbf{K}_{0}$  \\ \hline \hline
\end{tabular}
\caption{This table explicitly shows the additional independent parity-even terms in the Lagrangian that involve the torsion 2-form, for each dimension from $D = 1$ to $D = 8$, in the absence of non metricity \cite{Mardones:1990qc}. Terms marked with (*) are contributions to the Lagrangian that are locally exact.} \label{expTterms}
\end{table}

\textcolor{black}{\section{Towards the metric-affine Lovelock's theorem} \label{sec4}}

In this section, we will follow the same strategy as in the previous section to obtain \textcolor{black}{a partial} generalization of Lovelock's theorem to a general non-Riemannian $D$-dimensional manifold involving both torsion and non metricity.  We will start from the following requirements:\footnote{\textcolor{black}{See footnote \ref{tacit}.}}
\begin{enumerate}[label={\it MAL\arabic*}.]
\item the affine connection is asymmetric and metric incompatible. \label{MAL1}
\item \textcolor{black}{the gravitational action is invariant under diffeomorphisms,} \label{MAL2} 
\item the corresponding Lagrangian is constructed out of the vielbein, the spin connection one-form, 
their exterior derivatives, and products thereof, without using the Hodge star operation \textcolor{black}{(except for the same ambiguity as in the Mardones and Zanelli's construction \cite{Mardones:1990qc})}. \label{MAL3}
\end{enumerate}

\subsection{The Lovelock's invariants}
In principle, Eq. \eqref{lov01} can be generalized with the curvature 2-form of the metric-affine spacetime as
\begin{equation}
\textbf{L}_{k}^{(D)} \equiv \textbf{R}^{a_1 a_2}\wedge ... \wedge \textbf{R}^{a_{2k-1}a_{2k}}\wedge \star \textbf{$\vartheta$}_{a_1 ... a_{2k}} \,.
\label{con01}
\end{equation}
However, this expression implies that in $D=2k$ (the critical dimension), the term $\textbf{L}_{k}^{(2k)}$ is no longer a total derivative, as was proved in Ref. \cite{JANSSEN2019134996}. For instance, the Einstein-Palatini term in $D=2$ is given by
\begin{equation}
\textbf{L}_{1}^{(2)} \equiv \mathcal{E}^{a}_{\hspace{2mm}b}\textbf{R}_{a}^{\hspace{2mm}b} \,,
\end{equation}
which turns out to be
\begin{align}
\begin{aligned}
\mathcal{E}^{a}_{\hspace{2mm}b}\textbf{R}_{a}^{\hspace{2mm}b}&=\mathcal{E}^{a}_{\hspace{2mm}b}{\bm d}\omega_a^{\hspace{2mm}b}+\mathcal{E}^{a}_{\hspace{2mm}b}\textbf{$\omega$}_{c}^{\hspace{2mm}b} \wedge \textbf{$\omega$}_{a}^{\hspace{2mm}c}\\
&={\bm d}(\mathcal{E}^{a}_{\hspace{2mm}b} \omega_a^{\hspace{2mm}b})+\frac{1}{4}\mathcal{E}^{a}_{\hspace{2mm}b}\textbf{Q}_{c}^{\hspace{2mm}b} \wedge \textbf{Q}_{a}^{\hspace{2mm}c}\\
&={\bm d}(\mathcal{E}^{a}_{\hspace{2mm}b} \omega_a^{\hspace{2mm}b})+\frac{1}{4}\mathcal{E}^{a}_{\hspace{2mm}b}\hat{\textbf{Q}}_{c}^{\hspace{2mm}b} \wedge \hat{\textbf{Q}}_{a}^{\hspace{2mm}c} \,,
\end{aligned} \label{madQ}
\end{align}
\textcolor{black}{where 
\begin{equation}
\hat{\textbf{Q}}_{ab} \equiv \textbf{Q}_{ab}-\frac{1}{2}\gamma_{ab}\textbf{Q} \,,
\end{equation}
is the symmetric traceless part of $\textbf{Q}_{ab}$, the trace being defined as $\textbf{Q} \equiv \gamma^{ab} \textbf{Q}_{ab}$.}
In the second line of Eq. (\ref{madQ}), we have used an orthonormal gauge $\gamma_{ab}=\eta_{ab}$, with $\eta_{ab}$ being the components of the Minkowski matrix, and the anti-symmetry of $\mathcal{E}^{a}_{\hspace{2mm}b}$ which removes the anti-symmetric part of the spin connection,\footnote{Since the space-time manifold is 2-dimensional, in the case we are considering, and all indices in the components of the Levi-Civita tensor need be different from each other, the anti-symmetric part of the spin connection cannot survive due to the fact that the index ``$c$'' has to be different to the indices in the components of the Levi-Civita tensor.} while in the third line, we have employed the fact that \textcolor{black}{the piece containing $\textbf{Q}$ vanishes in the contraction with $\mathcal{E}^a_{\hspace{2mm} b}$} so that only the symmetric traceless part,  $\hat{\textbf{Q}}_{c}^{\hspace{2mm}b}$, 
survives.
Recalling that the space of $3$-forms in a 2-dimensional spacetime is 0-dimensional, the exterior derivative of any $2$-form is equal to zero \cite{lee2003introduction}. In addition, by Poincaré's lemma, this $2$-form is not only a closed form but also, \textcolor{black}{locally,} an exact one. Notice that this fact is clear in the absence of non metricity since Eqs. (\ref{lov02}) and (\ref{lovc12}) are total derivatives in two dimensions. Thus, to restore the total derivative property, this term in the Lagrangian must be corrected as 
\begin{equation}
\textbf{L}_{1}^{'(2)}\equiv \mathcal{E}^{a}_{\hspace{2mm}b}\Big(\textbf{R}_{a}^{\hspace{2mm}b}-\frac{1}{4}\hat{\textbf{Q}}_{c}^{\hspace{2mm}b} \wedge \hat{\textbf{Q}}_{a}^{\hspace{2mm}c}\Big) \,.
\end{equation}

Similarly, for $D=4$, the Gauss-Bonnet term is no longer a total derivative:
\begin{align}
\begin{aligned}
\textbf{L}_{2}^{(4)}\equiv&\mathcal{E}_{abcd}\textbf{R}^{ab}\wedge\textbf{R}^{cd} \\
=&\mathcal{E}^{a_1\hspace{4mm}a_3}_{\hspace{4mm}a_2\hspace{4mm}a_4}\Big({\bm d}\omega_{a_1}^{\hspace{3mm}a_2}\wedge {\bm d}\omega_{a_3}^{\hspace{3mm}a_4}\\
&+\frac{1}{2} {\bm d}\omega_{a_1}^{\hspace{3mm}a_2}\wedge \hat{\textbf{Q}}_{c_3}^{\hspace{3mm}a_4}\wedge \hat{\textbf{Q}}_{a_3}^{\hspace{3mm}c_3}\\
&+\frac{1}{16}\hat{\textbf{Q}}_{c_1}^{\hspace{3mm}a_2}\wedge \hat{\textbf{Q}}_{a_1}^{\hspace{3mm}c_1}\wedge \hat{\textbf{Q}}_{c_3}^{\hspace{3mm}a_4}\wedge \hat{\textbf{Q}}_{a_3}^{\hspace{3mm}c_3} \Big) \,,
\end{aligned}
\end{align}
where
\begin{equation}
\hat{\textbf{Q}}_{ab}=\textbf{Q}_{ab}-\frac{1}{4}\gamma_{ab}\textbf{Q} \,.
\end{equation}
The only term in the previous expression that is a total derivative is
\begin{align}
\begin{aligned}
\mathcal{E}^{a_1\hspace{4mm}a_3}_{\hspace{4mm}a_2\hspace{4mm}a_4}&{\bm d}\omega_{a_1}^{\hspace{3mm}a_2}\wedge {\bm d}\omega_{a_3}^{\hspace{3mm}a_4}\\
&={\bm d}\Big(\mathcal{E}^{a_1\hspace{4mm}a_3}_{\hspace{4mm}a_2\hspace{4mm}a_4}\omega_{a_1}^{\hspace{3mm}a_2}\wedge {\bm d}\omega_{a_3}^{\hspace{3mm}a_4}\Big) \,.
\end{aligned}
\end{align}
Recalling that the space of the $5$-forms in a 4-dimensional spacetime is 0-dimensional, the exterior derivative of any $4$-form is equal to zero \cite{lee2003introduction}. In addition, by Poincaré's lemma, this $4$-form is not only a closed form but also, \textcolor{black}{locally,} an exact one. As in the previous example, this fact is clear in the absence of non metricity since Eqs. (\ref{lov03}) and (\ref{gb4}) are total derivatives in four dimensions. Thus, to restore the total derivative property, this term in the Lagrangian must be corrected as was with the Einstein-Palatini term. The corrected term in the Lagrangian is given by 
\begin{align}
\begin{aligned}
\textbf{L}_{2}^{'(4)} \equiv &\mathcal{E}^{a_1\hspace{4mm}a_3}_{\hspace{4mm}a_2\hspace{4mm}a_4}\Big(\textbf{R}_{a_1}^{\hspace{3mm}a_2}-\frac{1}{4}\hat{\textbf{Q}}_{c_1}^{\hspace{3mm}a_2} \wedge \hat{\textbf{Q}}_{a_1}^{\hspace{3mm}c_1}\Big)\wedge \\
&\Big(\textbf{R}_{a_3}^{\hspace{3mm}a_4}-\frac{1}{4}\hat{\textbf{Q}}_{c_3}^{\hspace{3mm}a_4} \wedge \hat{\textbf{Q}}_{a_3}^{\hspace{3mm}c_3}\Big) \,.
\end{aligned}
\end{align}

It is easy to recognize that, for an even dimension, the $\textbf{L}_{k}^{(2k)}$ term in the Lagrangian must be corrected by 
\begin{align}
\begin{aligned}
\textbf{L}_{k}^{'(2k)}\equiv &\Big(\textbf{R}^{a_1 a_2}-\frac{1}{4}\hat{\textbf{Q}}_{c_1}^{\hspace{3mm}a_2} \wedge \hat{\textbf{Q}}^{a_1 c_1}\Big)\wedge ... \\
&\wedge \Big(\textbf{R}^{a_{2k-1}a_{2k}}-\frac{1}{4}\hat{\textbf{Q}}_{c_{2k-1}}^{\hspace{7mm}a_{2k}} \wedge \hat{\textbf{Q}}^{a_{2k-1} c_{2k-1}}\Big)\wedge \\
& \star \textbf{$\vartheta$}_{a_1 ... a_{2k}} \,,
\end{aligned}
\end{align}
where
\begin{equation}
\hat{\textbf{Q}}_{ab}=\textbf{Q}_{ab}-\frac{1}{2k}\gamma_{ab}\textbf{Q} \,.
\end{equation}

Extrapolating, \textcolor{black}{which is a sufficient but, a priori, not a necessary procedure,} the correct $k$-th metric-affine Lovelock's invariant for a $D$-dimensional spacetime \textcolor{black}{should} take the form
\begin{align}
\begin{aligned}
\textbf{L}_{k}^{'(D)}=&\Big(\textbf{R}^{a_1 a_2}-\frac{1}{4}\hat{\textbf{Q}}_{c_1}^{\hspace{3mm}a_2} \wedge \hat{\textbf{Q}}^{a_1 c_1}\Big)\wedge ... \\
&\wedge \Big(\textbf{R}^{a_{2k-1}a_{2k}}-\frac{1}{4}\hat{\textbf{Q}}_{c_{2k-1}}^{\hspace{7mm}a_{2k}} \wedge \hat{\textbf{Q}}^{a_{2k-1} c_{2k-1}}\Big)\wedge \\
& \star \textbf{$\vartheta$}_{a_1 ... a_{2k}} \,.
\end{aligned}
\end{align}
This expression reproduces Eq. (\ref{lovc01}), when non metricity vanishes, and Eq. (\ref{lov01}), when both torsion and non metricity vanish.

\subsection{The other invariants}
 In the presence of non metricity, the spin connection has an antisymmetric and a symmetric part implying that the $\textbf{R}_A$ and $\textbf{t}_A$ with odd $A$ and the $\textbf{V}_A$ with even $A$ no longer vanish. Moreover, Eqs. (\ref{lovc02}) - (\ref{lovc05}) are no longer related through Eqs. (\ref{lovc08}) - (\ref{lovc11}); the reason is that the Bianchi identities are generalized in the presence of non metricity (see Eq. (\ref{bi})). Let us define the next new invariants
\begin{align}
\textbf{K}_{A}'&\equiv \textbf{$\vartheta$}^{a_1}\wedge\textbf{R}_{a_1}^{\hspace{3mm}a_2}\wedge...\wedge\textbf{R}_{a_{A}}^{\hspace{4mm}b}\wedge \textbf{T}_{b} \,, \\
\textbf{TQV}_{A}&\equiv \textbf{T}^{a_1}\wedge\textbf{R}_{a_1}^{\hspace{3mm}a_2}\wedge...\wedge\textbf{R}_{a_{A}}^{\hspace{4mm}b}\wedge \textbf{Q}_{ab}\wedge \textbf{$\vartheta$}^{a} \,, \\
\textbf{VQV}_{A}&\equiv \textbf{$\vartheta$}^{a_1}\wedge\textbf{R}_{a_1}^{\hspace{3mm}a_2}\wedge...\wedge\textbf{R}_{a_{A}}^{\hspace{4mm}b}\wedge \textbf{Q}_{ab}\wedge \textbf{$\vartheta$}^{a} \,.
\end{align}

Then, the Bianchi identities in Eq. (\ref{bi}) become
\begin{align}
{\bm d}\Big(\textbf{R}_{A}\Big)&=0 \,, \\
{\bm d}\Big(\textbf{K}_{A} \Big)&=\textbf{V}_{A+1}+\Big(\textbf{t}_{A}-\textbf{TQV}_{A}\Big) \,, \\
{\bm d}\Big( \textbf{V}_{A} \Big)&=\textbf{K}_{A}-\Big(\textbf{K}_{A}'-\textbf{VQV}_{A}\Big) \,, \\
{\bm d}\Big(\textbf{t}_{A}-\textbf{TQV}_{A}\Big)&=\Big(\textbf{K}_{A+1}'-\textbf{VQV}_{A+1}\Big)-\textbf{K}_{A+1} \,, \\
{\bm d}\Big(\textbf{K}_{A}'-\textbf{VQV}_{A}\Big)&=\Big(\textbf{t}_{A}-\textbf{TQV}_{A}\Big)+\textbf{V}_{A+1} \,,
\end{align}
which show that only three independent pieces are required to construct the Lagrangian.  We will select $\textbf{K}_{A}$, $\textbf{V}_{A}$, and $\textbf{TQ}_{A} \equiv \textbf{t}_{A}-\textbf{TQV}_{A}$. Thus, the expression that generalizes Eq. (\ref{lovc06}) is
\begin{align}
\begin{aligned}
\tilde{\textbf{L}'}_{\textbf{A}}^{(D)}\equiv &\textbf{R}_{A_1}\wedge...\wedge\textbf{R}_{A_r}\wedge\textbf{TQ}_{B_1}\wedge \\
&...\wedge\textbf{TQ}_{B_s}\wedge\textbf{V}_{C_1}\wedge...\wedge\textbf{V}_{C_u}\\
&\wedge\textbf{K}_{D_1}\wedge...\wedge\textbf{K}_{D_v} \,,
\end{aligned}
\end{align}
so that \textcolor{black}{the Lagrangian in $D$ dimensions, emphasizing that this construction is an extrapolation of that of Mardones and Zanelli's in Ref. \cite{Mardones:1990qc} for parity-even terms, should be given by}
\begin{equation}
\textbf{L}_{MAL}^{'(D)}=\sum_{i=0}^{[D/2]} \alpha_{i}\textbf{L}_{i}^{'(D)}+\sum \tilde{\alpha}_{\textbf{A}}\tilde{\textbf{L}'}_{\textbf{A}}^{(D)} \,, \label{final}
\end{equation}
$\alpha_{i}$ and $\tilde{\alpha}_{\textbf{A}}$ being arbitrary constants. Again, the indices $\textbf{A}=(A_1,...,A_r,B_1,...,B_s,C_1,...,C_u,D_1,...,D_v)$ have to guarantee that the $\tilde{\textbf{L}'}_{\textbf{A}}^{(D)}$ are $D$-forms.

\subsection{Special cases}
For $D=2$, we have 
\begin{align}
\begin{aligned}
\textbf{L}_{MAL}^{'(2)}\equiv& \star \alpha_0 + \alpha_{1} \mathcal{E}^{a}_{\hspace{2mm}b}\Big(\textbf{R}_{a}^{\hspace{2mm}b}-\frac{1}{4}\hat{\textbf{Q}}_{c}^{\hspace{2mm}b} \wedge \hat{\textbf{Q}}_{a}^{\hspace{2mm}c}\Big)\\
&+\tilde{\alpha}_{1} \textbf{R}_{1},
\end{aligned}
\end{align}
where the corrected Einstein-Palatini term remains as a total derivative and the new term
\begin{equation}
\textbf{R}_{1}={\bm d}\omega_a^{\hspace{2mm}a} \,,
\end{equation}
is also a total derivative.

For $D=4$, we have
\begin{align}
\begin{aligned}
\textbf{L}_{MAL}^{'(4)}\equiv & \star \alpha_0 + \alpha_{1}\Big(\textbf{R}^{a_1 a_2}-\frac{1}{4}\hat{\textbf{Q}}_{c_1}^{\hspace{2mm}a_2} \wedge \hat{\textbf{Q}}^{a_1 c_1}\Big)\wedge \star \textbf{$\vartheta$}_{a_1 a_2}\\
&+\alpha_{2} \textbf{L}_{2}^{'(4)}+\tilde{\alpha}_0 \textbf{R}_{1}\wedge\textbf{R}_{1}\\
&+\tilde{\alpha}_1 \textbf{R}_{2}+\tilde{\alpha}_2 \textbf{TQ}_{0} +\tilde{\alpha}_3\textbf{V}_{1} \,,
\end{aligned}
\end{align}
where the corrected Gauss-Bonnet term ($\textbf{L}_{2}^{'(4)}$) is a boundary term, as well as $\textbf{R}_{1}\wedge\textbf{R}_{1}$ and $\textbf{R}_{2}$ are. In addition, thanks to the generalized Bianchi identities, we can reduce $\textbf{L}_{MAL}^{'(4)}$ to
\begin{align}
\begin{aligned}
\textbf{L}_{MAL}^{'(4)}=& \star \alpha_0 + \alpha_{1}\Big(\textbf{R}^{a_1 a_2}-\frac{1}{4}\hat{\textbf{Q}}_{c_1}^{\hspace{2mm}a_2} \wedge \hat{\textbf{Q}}^{a_1 c_1}\Big)\wedge \star \textbf{$\vartheta$}_{a_1 a_2}\\
&+(\tilde{\alpha}_2-\tilde{\alpha}_3) \textbf{TQ}_{0}\\
=& \star \alpha_0 +\alpha_{1}\Big(\textbf{R}^{a_1 a_2}-\frac{1}{4}\hat{\textbf{Q}}_{c_1}^{\hspace{2mm}a_2} \wedge \hat{\textbf{Q}}^{a_1 c_1}\Big)\wedge \star \textbf{$\vartheta$}_{a_1 a_2}\\
&+(\tilde{\alpha}_2-\tilde{\alpha}_3) \textbf{T}^{b}\wedge( \textbf{T}_{b}-\textbf{Q}_{ab}\wedge \textbf{$\vartheta$}^{a}) \,,
\end{aligned}
\label{EQEND}
\end{align}
which corresponds to the Einstein-Hilbert action plus three extra terms: a cosmological constant term, a torsion squared term, and a mixed torsion and non metricity term; if we chose $\tilde{\alpha}_2=\tilde{\alpha}_3$, only the terms $\textbf{L}_{0}^{'(4)}$ and $\textbf{L}_{1}^{'(4)}$ would remain in the Lagrangian; these quantities correspond to the cosmological constant and the Einstein-Hilbert term with the quadratic correction in the non metricity.

Table \ref{table3} lists the number of independent parity-even terms, involving the torsion 2-form and the non-metricity 1-form, to be added to the (modified) Lovelock's Lagrangian. Table \ref{table4} explicitly shows these terms; those marked with (*) are contributions to the Lagrangian that are locally exact.

\begin{table}[h!]
\begin{tabular}{c|c}
$D$ & $QT(D)$ \\ \hline
1 & 0    \\ \hline
2 & 1    \\ \hline
3 & 1    \\ \hline
4 & 4    \\ \hline
5 & 2    \\ \hline
6 & 7    \\ \hline
7 & 6    \\ \hline
8 & 17    \\ \hline \hline
\end{tabular}
\caption{This table shows the number of additional independent parity-even terms in the Lagrangian involving the torsion 2-form and the non-metricity 1-form, $QT(D)$, for each dimension from $D = 1$ to $D = 8$.} \label{table3}
\end{table}

\begin{table}[h!]
\begin{tabular}{c|c}
$D$ & $\tilde{\textbf{L}'}_{\textbf{A}}^{(D)}$ \\ \hline
2 & $\textbf{R}_{1}^{*}$    \\ \hline
3 & $\textbf{K}_{0}^{*}$    \\ \hline
4 & $\textbf{R}_{2}^{*}$, $\textbf{V}_{1}$, $\textbf{TQ}_{0}$, $\textbf{R}_{1}\wedge \textbf{R}_{1}^{*}$    \\ \hline
5 &   $\textbf{K}_{1}^{*}$, $\textbf{R}_{1}\wedge \textbf{K}_{0}^{*}$ \\ \hline
6 &  $\textbf{R}_{3}^{*}$, $\textbf{R}_{1}\wedge \textbf{R}_{2}^{*}$, $\textbf{R}_{1}\wedge \textbf{R}_{1}\wedge \textbf{R}_{1}^{*}$,    \\
 &  $\textbf{R}_{1}\wedge\textbf{V}_{1}$, $\textbf{R}_{1}\wedge\textbf{TQ}_{0}$, $\textbf{V}_{2}$, $\textbf{TQ}_{1}$    \\ \hline
7 &  $\textbf{R}_{2}\wedge \textbf{K}_{0}^{*}$, $\textbf{V}_{1}\wedge\textbf{K}_{0}$, $\textbf{TQ}_{0}\wedge \textbf{K}_{0}$, $\textbf{K}_{2}^{*}$,   \\  
& $\textbf{R}_{1}\wedge\textbf{R}_{1}\wedge \textbf{K}_{0}^{*}$, $\textbf{R}_{1}\wedge \textbf{K}_{1}^{*}$ \\ \hline
8 & $\textbf{R}_{4}^{*}$, $\textbf{R}_{2} \wedge \textbf{R}_{2}^{*}$, $\textbf{R}_{2} \wedge \textbf{V}_{1}$, $\textbf{V}_{3}$, $\textbf{V}_{1} \wedge \textbf{V}_{1}$,  \\ 
 & $\textbf{TQ}_{0} \wedge \textbf{TQ}_{0}$, $\textbf{R}_{2} \wedge \textbf{TQ}_{0}$, $\textbf{TQ}_{2}$,  $\textbf{V}_{1} \wedge \textbf{TQ}_{0}$, \\
& $\textbf{K}_{1}\wedge \textbf{K}_{0}$, $\textbf{R}_{1} \wedge \textbf{R}_{3}^{*}$, $\textbf{R}_{1} \wedge \textbf{R}_{1}\wedge \textbf{R}_{2}^{*}$, \\
& $\textbf{R}_{1} \wedge \textbf{R}_{1}\wedge \textbf{R}_{1}\wedge \textbf{R}_{1}^{*}$, $\textbf{R}_{1} \wedge\textbf{TQ}_{1}$, \\
& $\textbf{R}_{1} \wedge\textbf{R}_{1}\wedge\textbf{V}_{1}$, $\textbf{R}_{1} \wedge\textbf{R}_{1}\wedge\textbf{TQ}_{0}$, $\textbf{R}_{1} \wedge\textbf{V}_{2}$ 
  \\ \hline \hline
\end{tabular}
\caption{This table explicitly shows the additional independent parity-even terms in the Lagrangian that involve the torsion 2-form and the non-metricity 1-form, for each dimension from $D = 1$ to $D = 8$. Terms marked with (*) are contributions to the Lagrangian that are locally exact.} \label{table4}
\end{table}

\section{Conclusions} \label{dis}
Here, we have addressed the idea of generalizing Lovelock's programme to a general non-Riemannian spacetime, i.e., one that involves both torsion and non metricity. The essential ingredient of our construction has been the restoration of the total derivatives that are lost by the presence of non metricity \cite{JANSSEN2019134996}; 
\textcolor{black}{the introduction of the latter,} in turn, has allowed us to obtain the generalized Bianchi identities. Thus, we have found a selected family of parity-even classical gravitational theories that reduces to the Lovelock's family \cite{Lovelock:1969vyr,Lovelock:1970zsf,Lovelock:1971yv,Lovelock:1972vz} for a Riemannian spacetime and to the Mardones and Zanelli's one \cite{Mardones:1990qc} for a non-Riemannian spacetime where the affine connection is metric compatible. For $D=4$, this family reduces to GR in the former case \cite{Lovelock:1969vyr,Lovelock:1970zsf,Lovelock:1971yv,Lovelock:1972vz}, \textcolor{black}{whereas, for the latter case, it includes EC.}


\textcolor{black}{A very interesting question about the propagating degrees of freedom was formulated in Ref. \cite{Mardones:1990qc}: would the torsion propagate in the Mardones and Zanelli's theories of gravity? The authors' answer was that torsion does not propagate for $D\le 6$; however, for $D>6$, the equations become very complicated and the counting of degrees of freedom becomes obscure \cite{Mardones:1990qc}. For the metric-affine Lovelock's gravity found in this paper, Eq. (\ref{EQEND}) allows us to conclude that, for $D = 4$, torsion and non metricity do not propagate;\footnote{The reason is that quadratic contributions in both torsion and non metricity do not produce dynamical terms but just algebraic ones at the level of field equations (see Ref.  \cite{blagojevic2001gravitation}).} in contrast, for $D\geq 5$, and to the best of our knowledge, the Gauss-Bonnet term contributes to the field equations and could induce propagation of the new geometrical degrees of freedom.} 


\textcolor{black}{The analysis carried out in this paper has shown that the Mardones and Zanelli's construction of Ref. \cite{Mardones:1990qc}, although is maybe complete according to \ref{MZ1} to \ref{MZ3}, does not conform to the spirit of Lovelock's construction.  This is the reason why the gravitational theory selected by the thermodynamic Jacobson's approach that was unveiled in Ref. \cite{Martinez:2026lmk} does not belong to Mardones and Zanelli's set.  Our metric-affine Lovelock's construction, having relied on the Mardones and Zanelli's set of gravitational theories, is as incomplete as the latter one is.  It will be the subject of forthcoming research the full construction of the metric-affine version of the Lovelock's theorem by suitably modifying the requirement \ref{MAL3}. Of course, the set of theories given by Eq. (\ref{final}) will be contained in the results of the full construction.}

\begin{acknowledgments}
Jhan N. Martínez has been funded by Universidad Industrial de Santander through the Expertos Icetex 2026 Programme and by Universidad Antonio Nariño under grant number VCTI 2252026. Jhan N. Martínez, Yeinzon Rodríguez, and José F. Rodríguez have been funded by Universidad Antonio Nariño under grant number VCTI 2232026. Yeinzon Rodríguez has been funded by Universidad Antonio Nariño under grant numbers VCTI 2024211, VCTI 2025205, and VCTI 2252026.
\end{acknowledgments}

\bibliography{apssamp,sample}
\end{document}